# Observation of Temporal Topological Anderson Insulators

Xiaoqi Zhou[1, 2+], Weixuan Zhang[1, 2+*] and Xiangdong Zhang[1, 2*]

[1]*Key Laboratory of advanced optoelectronic quantum architecture and measurements of Ministry of Education, Beijing Institute of Technology, 100081, Beijing, China.*

[2]*Beijing Key Laboratory of Quantum Matter State Control and Ultra-Precision Measurement Technology, School of Physics, Beijing Institute of Technology, 100081, Beijing, China.*

+*These authors contributed equally.*

*Correspondence to Xiangdong Zhang (zhangxd@bit.edu.cn) or Weixuan Zhang (zhangwx@bit.edu.cn).

**Spatial disorder can drive a topologically trivial insulator into a phase that supports protected boundary states, giving rise to topological Anderson insulators. In a periodically modulated electromagnetic medium, a wave can likewise localize at a temporal interface between two modulation sequences with distinct momentum-gap topologies. However, temporal disorder is generally expected to disrupt periodicity and can narrow or even close the momentum gap that supports such topological states. Whether temporal disorder can itself induce nontrivial momentum-gap topology and how the resulting transition can be observed experimentally remain open questions. Here, we report the first theoretical construction of a temporal topological Anderson insulator in a time-varying electromagnetic medium and its experimental realization in an equivalent time-varying circuit. Specifically, we consider two identical, topologically trivial photonic time crystals (PTCs) and introduce temporal disorder into only one of them while preserving chiral symmetry. Remarkably, increasing the disorder strength drives the disordered PTC into a topologically nontrivial phase without changing the mean refractive index contrast, thereby creating a topologically protected temporal interface state. This disorder-induced topological phase transition is characterized by a quantized change in the winding number from zero to one. Experimentally, we design and fabricate a spatiotemporally modulated circuit and observe the temporal topological Anderson insulator through wave localization at a prescribed instant when the disorder is switched off. Our work extends the concept of topological Anderson insulators from space to time, establishes a theoretical framework for disorder-induced momentum-gap topology and opens a route to programmable control of topological wave localization in the time domain.**

The discovery of Anderson localization established that multiple scattering can halt wave transport even in the absence of absorption [1,2]. In a two-dimensional quantum well, however, the same disorder that localizes bulk states can induce quantized edge transport in a sample whose clean limit is topologically trivial [3,4]. This coexistence defines the original topological Anderson insulator. Subsequent work extended the mechanism to three dimensions and periodically driven systems [5,6]. Its origin is particularly transparent in a one-dimensional Su–Schrieffer–Heeger chain, where the competition between intracell and intercell couplings determines the bulk topology [7,8]. Randomizing the bonds removes translation symmetry, yet a real-space winding number remains well defined in the localized phases as long as chiral symmetry is preserved [9–11]. As illustrated in Fig. 1(a), introducing sufficiently strong coupling disorder into one half of an initially trivial chain can drive this region into a topologically nontrivial phase, while the other half remains trivial. The resulting difference in bulk topology gives rise to a protected interface state that spatially confines waves near the boundary between the disordered and ordered regions [9–12]. Experimental evidence for topological Anderson insulators was first reported in photonic waveguide arrays, where disorder induced unidirectional edge transport in an otherwise topologically trivial lattice [13]. In parallel, experiments with ultracold atoms in a synthetic lattice directly revealed the disorder-induced change in bulk topology through measurements of the mean chiral displacement [14]. Topological Anderson phases have also been observed in acoustic, electrical and non-Hermitian photonic systems [15–17]. Subsequent experiments probed boundary states in a gapless bulk [18], helical edge transport [19] and successive disorder-driven transitions [20]. These findings reveal the constructive role of disorder in creating nontrivial topological phases and establish disorder as an additional degree of freedom for engineering topological wave transport and localization, with potential applications in robust waveguiding, signal filtering and reconfigurable topological devices.

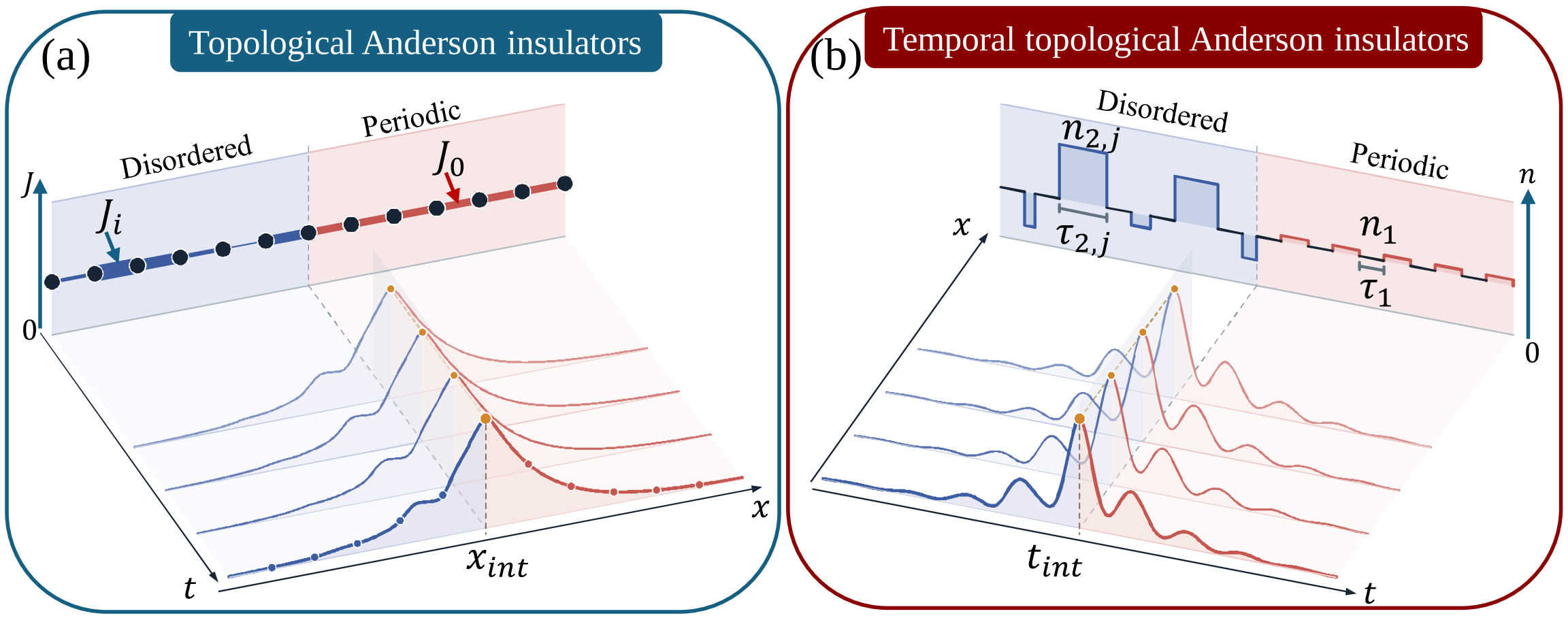

**Figure 1 | Spatial and temporal topological interfaces created by disorder.** Blue and red denote the disordered and periodic regions. Gold dots mark intensity maxima in successive cross sections. **(a).** Line thickness represents the coupling between equally spaced sites. When disorder changes the winding number on the left, the intensity remains concentrated near $x_{\text{int}}$ at successive times. **(b).** The index and duration of every second time layer fluctuate together until the periodic drive resumes at $t_{\text{int}}$. The displacement intensity of a single wave-number component then peaks near the same instant at different positions.

On the other hand, recent investigations have shown that temporal modulation provides a new degree of freedom for engineering topological phases beyond those accessible in static systems [21–24]. A sudden change in the refractive index of a spatially uniform medium produces temporally reflected and refracted waves with the same wave number [25–30]. Under periodic modulation, interference between successive scattering events divides momentum space into bands and gaps in photonic time crystals (PTCs) [31–35]. This structure enables amplification [36], modifies radiation from emitters and free electrons [37,38] and, in nonlinear media, supports gap solitons [39]. Of particular interest is the coexistence of exponentially growing and decaying modes within a momentum gap, which enables wave localization at a specific instant in time. When the growing mode of one PTC matches the decaying mode of a subsequent PTC, the field becomes localized around their temporal interface. The emergence of such temporal interface states is intimately related to the topological properties of the common momentum gap, which can be characterized by the Zak phases of the associated momentum bands [40–46]. Alongside these advances in temporal topology, the intriguing physical effects of temporal disorder in PTCs have also attracted considerable attention. Within a momentum band, temporal disorder can suppress the mean group velocity while simultaneously inducing exponential growth of the mean wave energy [47–49]. Inspired by Anderson localization in periodically driven quantum systems [50–52], recent theoretical studies have further predicted that temporal disorder can localize waves within a single momentum band around a random instant in time [53]. In a momentum gap, however, temporal disorder can suppress wave amplification [47] and even close the gap at sufficiently strong disorder [54]. These findings raise a fundamental question of whether introducing temporal disorder into one of two otherwise identical and topologically trivial PTCs can create a topological state localized at their temporal interface (Fig. 1(b)), and how such a disorder-induced topological phase transition can be experimentally observed.

In this work, we theoretically propose and experimentally demonstrate a temporal topological Anderson insulator. Our central idea is to exploit temporal disorder to create a topological distinction between two initially identical PTCs. To this end, we construct a class of temporally disordered PTCs in which the refractive index and duration of each fluctuating temporal layer are correlated to preserve chiral symmetry despite the absence of temporal periodicity. By analytically solving the electromagnetic wave equation, we establish a direct relation between the disorder strength and the effective mass governing the momentum-gap topology. Interestingly, although the average refractive indices remain unchanged, temporal disorder progressively reduces the effective mass and eventually reverses its sign, accompanied by a transition of the winding number from zero to one. This topological transition enables a growing mode in the disordered PTC to continuously evolve into a decaying mode in the periodic PTC, giving rise to a topologically protected temporal interface state. To experimentally verify these predictions, we establish a correspondence between the time-varying electromagnetic medium and an eight-node inductor–capacitor (LC) ring with synchronous capacitance modulation. As the disorder strength increases, the measured voltage peaks more frequently near the temporal interface, consistent with the predicted localization. Our results provide a physical mechanism for engineering momentum-gap topology through temporal disorder and offer a versatile experimental platform for exploring disorder-induced topological phenomena in time-varying systems.

**Theoretical construction of temporal topological Anderson insulators.** We consider a spatially uniform PTC in which the refractive index alternates between $n_1$ and $n_{2,0}$ for durations $\tau_1$ and $\tau_{2,0}$, respectively (Fig. 2(a)). Each period $T_0 = \tau_1 + \tau_{2,0}$ contains two switching events. The beginning and end of the $j$th layer of index $n_1$ are labeled by $A_j$ and $B_j$, and these two instants are grouped into a unit cell. We choose $\tau_1/n_1 = \tau_{2,0}/n_{2,0} = \tau$ so that the wave accumulates the same phase in the two layers [55]. For a lossless, nondispersive medium with constant permeability and no free sources, Maxwell’s equations give

$$\partial_t^2 D(x,t) - \frac{c^2}{n^2(t)} \partial_x^2 D(x,t) = 0. \tag{1}$$

Since the medium is uniform in space, the wave number $k$ is conserved. Substituting $D(x,t) = D(t)\exp(ikx)$ into Eq. (1) gives $\ddot{D} + (ck/n_i)^2 D = 0$ in a layer of index $n_i$, where $c$ is the speed of light in vacuum. A higher index lowers the oscillation frequency, but the longer duration of that layer exactly compensates for this reduction. The phase advance is therefore $\theta = kc\tau$ in either layer. Matching the displacement and its time derivative across successive switches gives the quasifrequency $\Omega$ of the PTC (see Supplementary Note 1 for details). Figs. 2(b1)-(b3) show how the spectrum evolves as we vary the index ratio $r = n_2/n_1$ while retaining equal phase advances with $\theta = 5\pi/2$. At $r = 10/11$, the shaded interval contains two solutions at each real wave number, one growing and the other decaying exponentially in time. When $r = 1$, the refractive index no longer changes and the gap closes. Increasing $r$ to $1.1$ reopens the gap. At its center, the magnitude of the logarithmic gain per period is $|\ln r|$. The two reciprocal ratios in Figs. 2(b1) and 2(b3) thus give the same magnitude of logarithmic gain per period at the gap center, even though the order of the high- and low-index layers is reversed. The difference between these two PTCs becomes apparent when we compare the field at the switching times. At the $k$-gap center, the magnitude of the displacement measured at $A_j$ is multiplied by $r$ from one cycle to the next, whereas that measured at $B_j$ is multiplied by $1/r$. Thus, for $r = 10/11$, the field grows at successive $B$ instants and decays at successive $A$ instants. For $r = 1.1$, the opposite occurs. This reversal has a direct consequence for topological localization. If the first PTC is followed by the second, a field that grows at the $B$ instants before the junction can decay at those same instants afterwards. The two PTCs can therefore confine a wave near their junction even though their gap-center gains are identical.

This reversal also has a simple interpretation in terms of the one-dimensional chain. The displacement values at successive switching times play the role of wave amplitudes on alternating sites of a chain. The two links in each period connect $A_j$ to $B_j$ and $B_j$ to $A_{j+1}$, with respective coupling strengths $v = r/(1 + r)$ and $w = 1/(1 + r)$ (see Supplementary Note 2 for details). Each link connects an $A$ site to a $B$ site, which gives the chain its chiral symmetry. With the unit cell of Fig. 2(a), stronger coupling between cells gives the nontrivial phase, whereas stronger coupling within a cell gives the trivial phase. The winding number $\nu$ distinguishes these possibilities by counting how many times the complex coupling $v + w\exp(iq)$ encircles the origin as the phase $q$ across a cell advances by $2\pi$. The path is a circle of radius $w$ centered at $v$. It encloses the origin for $r < 1$ and misses it for $r > 1$. The closing and reopening of the gap in Fig. 2b thus separate phases with $\nu = 1$ and $\nu = 0$, respectively.

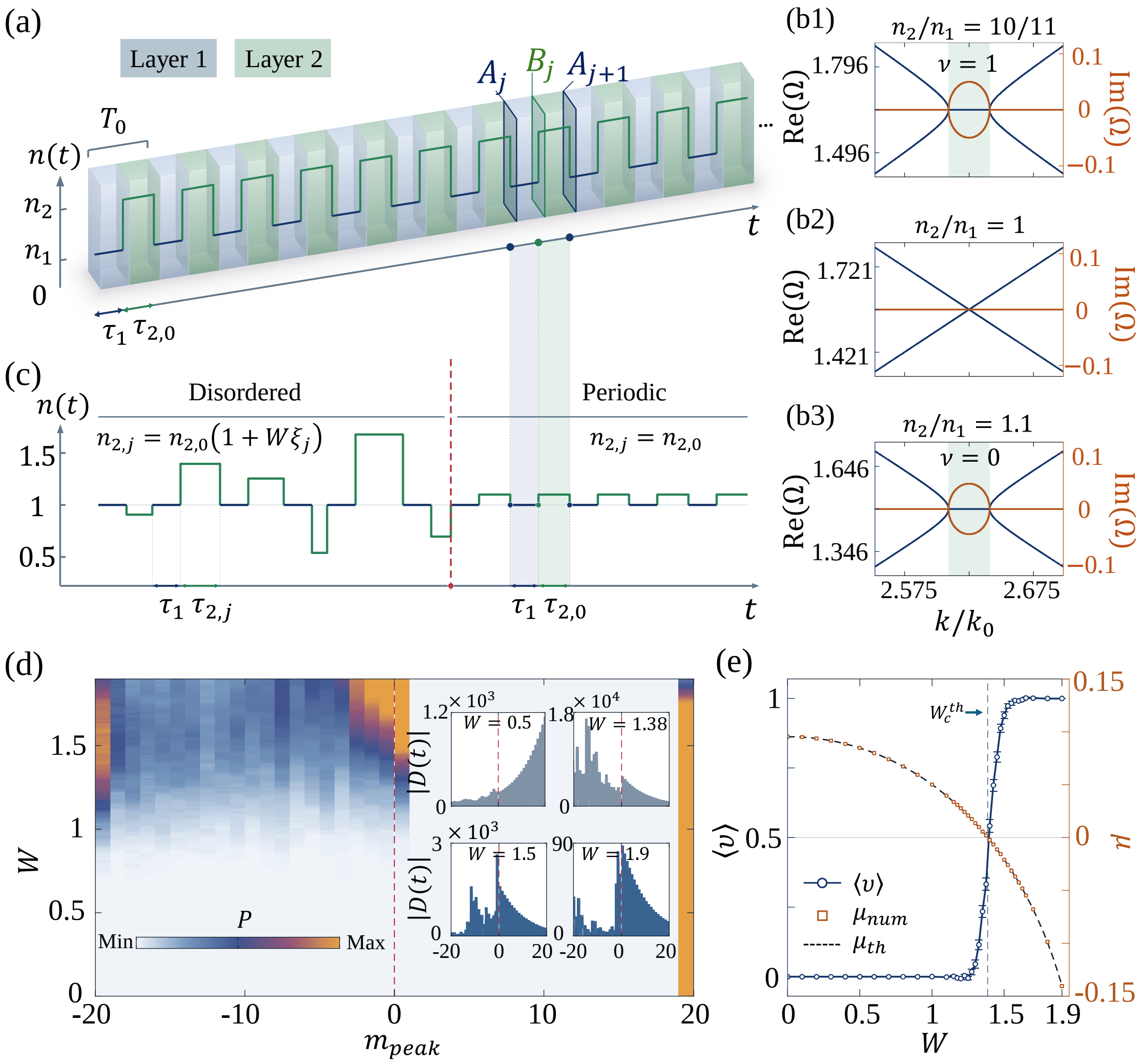

**Figure 2 | Disorder-induced change in bulk topology and localization at a temporal interface. (a).** A periodically modulated photonic time crystal. Blue and green denote the layers with refractive indices $n_1 = 1$ and $n_{2,0} = 1.1$, respectively. $A_j$, $B_j$ and $A_{j+1}$ mark three consecutive temporal boundaries. The shaded projection corresponds to one reference period in **(c)**. **(b1)-(b3).** Quasi-frequency spectra for refractive index ratios $n_2/n_1 = 10/11$, 1 and 1.1, respectively. The blue and orange curves represent the real and imaginary parts of the quasi-frequency $\Omega$, respectively. The light green shading indicates the momentum gap. In **(b2)**, the two bands cross at $k/k_0 = 2.625$. **(c).** The red dashed line marks the temporal interface. Before the interface, the height and width of each green step represent the randomly varying refractive index and layer duration, respectively. After the interface, the modulation becomes periodic. **(d).** Probability distribution $p(m_{\text{peak}} \mid W)$ of the position of the layer pair with the largest time-averaged intensity, estimated from 2000 realizations at each disorder strength. Insets show $|D(t)|$ against $(t - t_{\text{int}})/T_0$ for $W = 0.50$, $1.38$, $1.50$ and $1.90$ on different vertical scales. **(e).** Mean winding number (blue circles, left axis) and numerical mass $\mu_{num}$ (orange squares, right axis). Error bars give standard errors of the mean. The black dashed curve shows the analytical mass $\mu_{th}$.

In the periodic system, creating a topological interface requires reversing the relative strengths of the two couplings. We now show that temporal disorder can achieve this reversal even when the mean refractive indices remain unchanged. We start with two identical copies of the trivial PTC placed consecutively in time. At their junction, $t_{\text{int}}$, the first layer of a new period begins. We leave the later PTC unchanged and introduce fluctuations only in the earlier one (Fig. 2(c)). In each pair of layers, the first retains its original index and duration, while the second is chosen according to

$$n_{2,j} = n_{2,0}(1 + W\xi_j), \qquad \tau_{2,j} = n_{2,j}\tau. \tag{2}$$

Here, $W$ controls the disorder strength, and the independent random numbers $\xi_j$ are drawn uniformly from $[-1/2,1/2]$. We restrict $W$ to $0 \leq W < 2$ to keep all indices positive. A layer with a larger index lasts proportionally longer, so every layer still imparts the same phase. This correlation preserves chiral symmetry even though the earlier sequence is no longer periodic. It also lets us compare the field at the same incident wave number for every disorder strength. We choose the center of the reference gap, where the contrast between growth and decay is greatest. The condition $k_{\mathrm{in}}c\tau = 5\pi/2$ gives $k_{\mathrm{in}}/k_0 = 2.625$ for $k_0 = 2\pi/(cT_0)$. If a wave grows throughout both crystals, its intensity should peak near the end of the observation window. If it grows in the first PTC and decays in the second, the peak should move toward the instant at which the fluctuations stop. We test this prediction by launching a unit-amplitude plane wave and solving Eq. (1) for eighty disordered layer pairs followed by sixty periodic layer pairs. For each realization, we restrict the peak search to the last twenty pairs before $t_{\mathrm{int}}$ and the first twenty pairs after it. Within this window, we identify the pair with the largest time average of $|D(t)|^2$ (see Supplementary Note 3 for details). Fig. 2(d) shows the probability of finding the peak in each pair, estimated from 2000 independent realizations at each $W$. Under weak disorder, most peaks occur near the end of the search window, as illustrated by the trace at $W = 0.50$. As disorder increases, peaks become more frequent near the interface. At $W = 1.38$, several local maxima compete and the largest precedes the junction. In the examples at $W = 1.50$ and $1.90$, the field reaches its maximum near the junction, and its envelope then decreases over the post-interface interval shown.

The key observation in Fig. 2(d) is that the field changes from growth to decay in the part of the PTC that we never modify. The later PTC always amplifies the same mode and attenuates the other. The earlier sequence must therefore determine which mode dominates when the wave reaches the junction. To find how this selection occurs, we follow the displacement and its time derivative through a layer of index $\eta_\ell$ beginning at $t_\ell$. Writing these quantities as $\boldsymbol{f}_\ell = [D(t_\ell), \dot{D}(t_\ell)/(ck)]^{\mathrm{T}}$, we obtain from Eq. (1)

$$\boldsymbol{f}_{\ell+1} = T_\ell \boldsymbol{f}_\ell, \qquad T_\ell = \begin{pmatrix} \cos\theta & \eta_\ell \sin\theta \\ -\sin\theta/\eta_\ell & \cos\theta \end{pmatrix}. \tag{3}$$

At the gap center, applying Eq. (3) twice recovers the simple multiplication rule of the periodic PTC, except that the index ratio now varies from pair to pair. A pair with ratio $r_j = n_{2,j}/n_1$ multiplies the magnitude of the field at successive $A$ instants by $r_j$ and that at successive $B$ instants by $1/r_j$. After many pairs, the field therefore depends on the product of the ratios. Taking the logarithm converts this product into a sum. The mean logarithmic gains per layer pair at successive $A$ and $B$ boundaries are $\mu$ and $-\mu$, respectively, where

$$\mu = \langle \ln r_j \rangle = \ln r_0 + \langle \ln(1 + W\xi_j) \rangle, \qquad r_0 = n_{2,0}/n_1. \tag{4}$$

The magnitude of $\mu$ sets the asymptotic rate of exponential growth or decay per layer pair. The $A$ mode grows on average for $\mu > 0$ and the $B$ mode for $\mu < 0$. Because its sign distinguishes the two topological phases, $\mu$ plays the role of an effective mass in the equivalent chiral chain. In the periodic PTC, the gain depends on the fixed index ratio $r_0 = 1.1$. In the disordered PTC, it depends on the geometric mean of the index ratios. To see why this distinction matters, consider two layers whose indices lie equally far above and below the reference value. Their ratios $r_0(1 + \delta)$ and $r_0(1 - \delta)$ have the same arithmetic mean $r_0$ as the ratios of two unperturbed layers, but their product is $r_0^2(1 - \delta^2)$, smaller than $r_0^2$ for any nonzero fluctuation. Increasing the fluctuations therefore reduces the accumulated gain of the $A$ mode and increases that of the $B$ mode.

Evaluating the average in Eq. (4) for the uniform distribution of $\xi_j$ shows that the geometric mean of the index ratios reaches unity at $W_{\mathrm{c}}^{\mathrm{th}} \simeq 1.3860$ (see Supplementary Note 4 for details). The numerical mass $\mu_{num}$ crosses zero at $W \simeq 1.3865$ (Fig. 2(e)), in close agreement with $W_{\mathrm{c}}^{\mathrm{th}}$. Above this threshold, the earlier crystal preferentially amplifies the mode that the later crystal attenuates, even though the mean index ratio remains $1.1$ in both.

A change in amplification explains the shift in peak position, but establishing a topological transition requires an independent calculation of the winding number. Since the disordered sequence has no repeating unit, we calculate the winding directly from the couplings between successive switching times [9,14]. To obtain these couplings, we eliminate the time derivative between adjacent layers in Eq. (3). For completeness, let $D_\ell = D(t_\ell)$ and $M_\ell = 1/\eta_{\ell-1} + 1/\eta_\ell$. Rescaling the displacement as $\Psi_\ell = \sqrt{M_\ell} D_\ell$ gives equal coupling strengths in the two directions along each link. The resulting chain is described by

$$J\Psi = \lambda\Psi, \quad \lambda = \cos\theta, \quad J_{\ell,\ell+1} = J_{\ell+1,\ell} = \frac{1}{\eta_\ell \sqrt{M_\ell M_{\ell+1}}}. \tag{5}$$

Here, $J_{\ell,\ell+1}$ denotes the coupling strength between two neighboring sites corresponding to the switching times $t_\ell$ and $t_{\ell+1}$, and $\lambda = 0$ corresponds to the center of the reference gap. Disorder changes the strength of each link but never connects two $A$ sites or two $B$ sites. This is why the winding number remains meaningful after the loss of periodicity. We evaluate it in the interior of a finite chain and average over disorder realizations (see Supplementary Note 5 for details). As shown in Fig. 2(e), the mean winding number rises from nearly zero to nearly one in the same range of disorder strengths in which $\mu$ changes sign. Finite sequences sample slightly different proportions of high and low indices, so the ensemble average changes smoothly near the transition. The midpoint of this crossover, $\langle \nu \rangle = 0.5$, occurs at $W \simeq 1.3950$, close to the analytical prediction of $1.3860$. The earlier crystal has thus acquired a different bulk topology from the later one solely through the introduction of temporal disorder. The disorder-induced change in bulk topology provides a physical explanation for the emergence of temporal localization in Fig. 2(d). The existence of this temporal interface state is further confirmed by analytical mode matching and numerical eigenmode calculations based on a temporal supercell (see Supplementary Note 6). These results demonstrate that temporal disorder alone can create a topological interface between two otherwise identical PTCs, without requiring any change in their mean refractive index contrast.

**Experimental observation of temporal topological Anderson insulators.** The correspondence between circuit equations and tight-binding models has enabled electrical networks to simulate various topological states in static and time-modulated lattices [56–65]. Building on these advances, we design an eight-node LC ring to observe the temporal interface state shown in Fig. 2. Fig. 3(a) shows the circuit layout. Identical inductors $L$ connect adjacent nodes, with the link between nodes 8 and 1 closing the ring. The eight excitation branches prepare a standing wave by exciting two counterpropagating waves of equal amplitude with phase advances of $+\pi/4$ and $-\pi/4$ per node. The reflection symmetry of the ring gives the two waves the same dispersion. A common modulation line (green) changes the capacitances at all eight nodes simultaneously. Supplementary Note 7 describes the modulation sequence and the experimental setup.

Fig. 3(b1) shows how the time-varying capacitor at node 1 is implemented. The close-up photograph of the fabricated module in Fig. 3(b2) identifies the fixed capacitor bank and the AD633 analog multiplier. At each node $m$, the multiplier drives one terminal of the capacitor $C_0$ at a voltage of $V_m(t)V_\Omega(t)/V_P$, where $V_m$ is the node voltage, $V_\Omega$ is the common control voltage and $V_P = 10\,\mathrm{V}$. The charge drawn from the node equals that of a grounded capacitor with capacitance $C_m(t) = C_0[1 - V_\Omega(t)/V_P]$, as shown in Fig. 3(b1). Each plateau of the green waveform in Fig. 3(a) represents one temporal layer. Its height sets the capacitance, and its width sets the layer duration. Fig. 3(c1) shows the excitation circuit and the switch timing. Fig. 3(c2) i is a close-up photograph of the excitation module, with the coupling capacitor $C_d$ outlined in white. With the switches closed, the source at node $m$ applies $V_{\mathrm{s},m}(t) = V_\mathrm{d}\cos[2\pi(m-1)/8]\sin(2\pi f_\mathrm{d}t + \phi)$. Here, $m = 1, \ldots, 8$, $V_d = 10\,\mathrm{V}$ and $f_d = 7.54\,\mathrm{kHz}$. We set the common source phase to $\phi = \pi/4$ and open all eight switches after five drive cycles to excite both gap modes. Their relative amplitudes depend on the circuit response at release. During excitation, the coupling capacitor adds to the capacitance at each node. We compensate for this contribution by setting $C_m = C_\mathrm{ini} - C_d$, where $C_\mathrm{ini}$ is the target capacitance in the first layer after release. With the switches closed, Kirchhoff’s laws give the following equation for the node voltages (see Supplementary Note 8).

$$V_{m+1}(t) - 2V_m(t) + V_{m-1}(t) = LC_0\frac{\mathrm{d}^2}{\mathrm{d}t^2}[C_N(t)V_m(t)] - LC_\mathrm{d}\frac{\mathrm{d}^2}{\mathrm{d}t^2}V_{\mathrm{s},m}(t). \tag{6}$$

Here, $C_N = (C_m + C_d)/C_0$ is the normalized node capacitance during excitation. At release, all eight switches open, and we restore $C_m$ to $C_\mathrm{ini}$. The source term vanishes and $C_N = C_m/C_0$. For a wave with a phase advance $\kappa$ per node, the discrete second difference on the left-hand side of Eq. (6) becomes $-4\sin^2(\kappa/2)V_\kappa$. The charge amplitude $Q_\kappa = C_mV_\kappa$ then satisfies $\ddot{Q}_\kappa + [4\sin^2(\kappa/2)/(LC_m)]Q_\kappa = 0$. Comparing this equation with Eq. (1) at a fixed wave number identifies the capacitor charge and node voltage with the electric displacement and electric field, respectively, up to constant factors. Since the voltage across the fixed capacitor bank $C_0$ in Fig. 3(b1) is proportional to the stored charge, it also serves as a circuit analogue of the electric displacement. After the temporal interface, the effective capacitance $C_m$ varies periodically. Consequently, the node voltage and the voltage across $C_0$ grow or decay at the same rate. This allows us to probe temporal localization through the measured node voltage. Because the frequency depends on $\sin^2(\kappa/2)$, the same mapping applies to both waves forming the standing wave. This correspondence determines how to realize the equal-phase condition in the circuit. In a layer with capacitance $C_j$, the mode oscillates at $\omega_j = 2|\sin(\kappa/2)|/\sqrt{LC_j}$. To maintain the same phase advance in each layer, we set the layer duration $\tau_j$ to be proportional to $\sqrt{C_j}$. Specifically, we represent an index $n_j$ by $C_j/C_0 = n_j^2/\varepsilon_\mathrm{ref}$ and program the voltage and duration as $V_{\Omega,j} = V_P(1 - n_j^2/\varepsilon_\mathrm{ref})$ and $\tau_j = n_j\tau$. Thus a larger second-layer capacitance requires a longer step to maintain a phase advance of $5\pi/2$ per layer at the center of the reference k-gap. Changing the height and width of the second step together preserves this target phase even as the sequence becomes disordered.

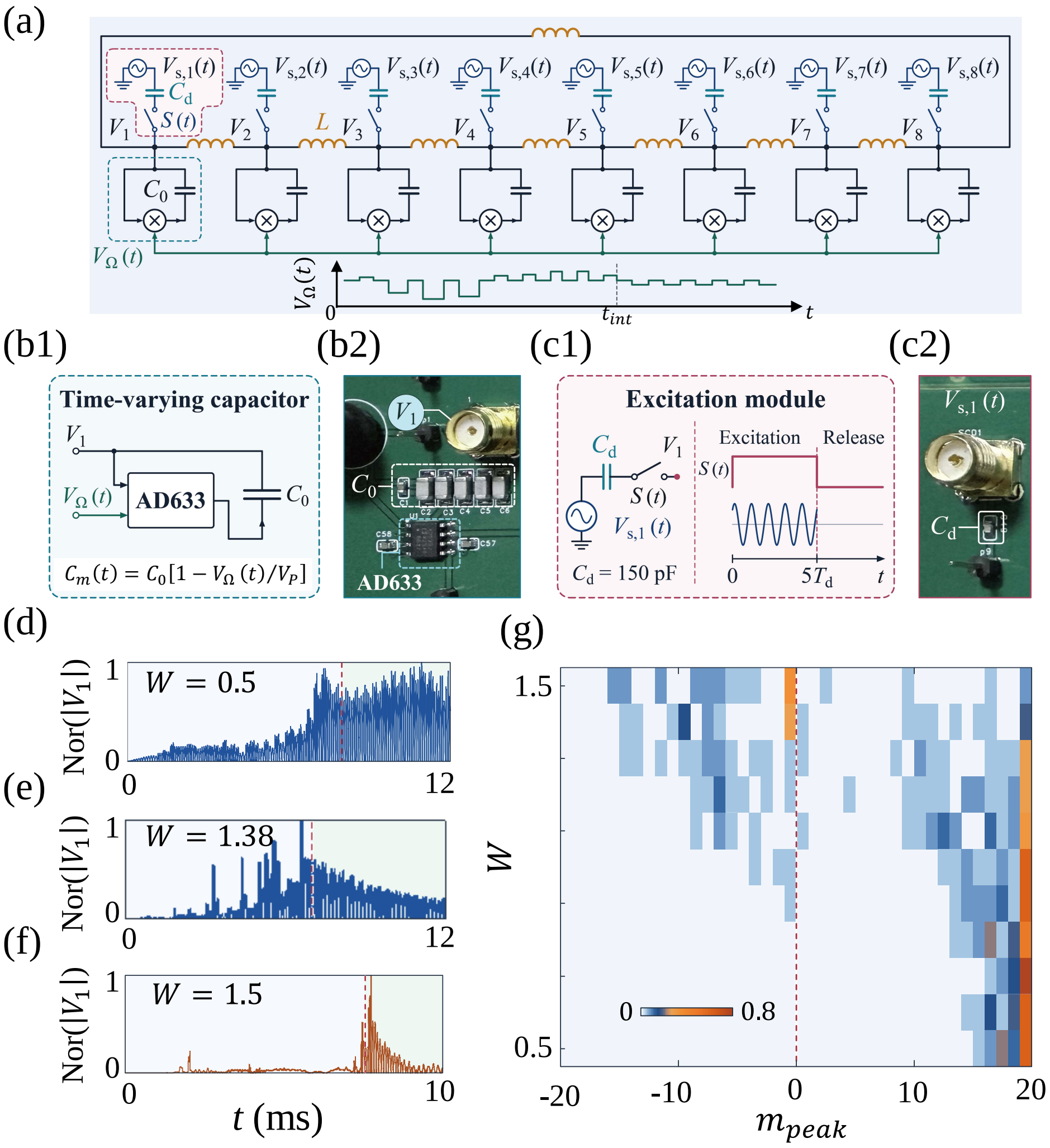

**Figure 3 | Temporal localization in an eight-node LC ring. (a).** Coupling inductors (orange, $L = 0.8\,\text{mH}$) connect the eight nodes. The common control voltage (green) becomes periodic at $t_{\text{int}}$. **(b1,b2).** Circuit and photograph of the capacitor bank ($C_0 = 1.5\,\mu\text{F}$) and the AD633 multiplier. **(c1,c2).** Excitation branch with $C_d = 150\,\text{pF}$. The switches open after five drive periods $T_d = 1/f_d$. **(d–f).** Normalized magnitude of the measured node voltage $|V_1(t)|$ for $W = 0.5$, $1.38$ and $1.5$, respectively. Red dashed lines mark the temporal interface. Its timing varies because the 20 disordered pairs have different total durations across realizations. Blue and green shading denote disordered and periodic modulation. **(g).** Measured distribution of peak positions for 30 distinct disorder sequences at each $W$. The horizontal axis gives the relative layer-pair index $m_{\text{peak}} = j_{\text{peak}} - 20.5$, where $j_{\text{peak}}$ is the pair containing the peak, numbered from 1 to 40 after release. The red dashed line at zero separates pairs 20 and 21, centered at $-0.5$ and $+0.5$, respectively.

In our experiments, the modulation sequence after release consisted of a disordered segment of 20 layer pairs followed by a periodic segment of 20 layer pairs. We recorded the voltage at node 1 for 30 independent sequences at each disorder strength. Figs. 3(d)-(f) show representative traces at three disorder strengths. The red dashed lines mark the temporal interface $t_{\text{int}}$ between the disordered and periodic segments. Even at fixed $W$, this time varies among realizations because disorder changes the duration of the second layer in each of the first 20 pairs. At $W = 0.5$ (Fig. 3(d)), the voltage envelope dips near the interface and then grows again, reaching its maximum near the end of the displayed interval. At this disorder strength, both PTCs remain in the same topologically trivial phase. The mode that grows on average in the disordered PTC matches the exponentially growing mode at the center of the periodic PTC’s k-gap. The wave therefore continues to be amplified after crossing the temporal interface. At $W = 1.38$, just below the predicted threshold ($W \simeq$ $1.386$), Eq. (4) gives a geometric mean amplification factor of $\exp(20\mu) \simeq 1.02$ for the $A$ mode over the 20 disordered pairs. Fluctuations among sequences can easily outweigh this 2% increase in amplitude and reverse the sign of the net logarithmic gain. The measured trace in Fig. 3(e) shows several peaks in the disordered segment, with the largest just before the interface. At $W = 1.5$ (Fig. 3(f)), the voltage reaches its maximum just after the interface and its envelope then decays. The contrast between Figs. 3(d) and 3(f) is particularly revealing. The same circuit is driven by the same periodic waveform after the temporal interface, yet the voltage grows in one case and decays in the other. The difference lies in the wave that reaches the temporal interface. Weak disorder leaves a large contribution from the mode that the periodic PTC amplifies. Strong disorder can instead amplify the other mode before the temporal interface, so the subsequent periodic drive acts predominantly on a mode that it attenuates. To assess whether dissipation is necessary for this reversal, we simulate the selected circuit mode with and without a uniform series resistance in the inductors. Supplementary Note 9 compares the two calculations for identical random sequences. Even in the absence of dissipation, the voltage envelope continues to grow after the temporal interface under weak disorder ($W = 0.5$) but decays under strong disorder ($W = 1.5$). These results support the interpretation of the observed localization as the interface response of a temporal topological Anderson insulator.

To determine how often the voltage peaks near the interface, we identify the layer pair containing the maximum of $|V_1(t)|$ in each measured trace. Because the duration of the disordered segment varies among realizations, we align the traces at their respective interfaces and express the peak position using the relative layer-pair index $m_{\mathrm{peak}}$. For each disorder strength, Fig. 3(g) shows the fraction of the 30 measured traces that peak in each pair. Under weak disorder, the peaks cluster near the end of the periodic segment. Their positions spread over a wider range near the transition. Under stronger disorder, more peaks occur near the interface, as in Fig. 2(d). The simulated voltage across $C_0$ exhibits the same trend in temporal localization as the measured node voltage (see Supplementary Note 10 for details).

**Conclusion.** In conclusion, we have theoretically predicted and experimentally observed a temporal topological Anderson insulator. Starting with two identical, topologically trivial PTCs, we introduce temporal disorder into the first while preserving chiral symmetry. Increasing the disorder strength reduces the geometric mean of the index ratios without changing the mean refractive index contrast. When the geometric mean falls below unity, the effective mass changes sign and the winding number of the first crystal changes from zero to one. Since the second crystal remains topologically trivial, the two crystals now support a temporal interface state whose envelope grows in the disordered crystal and decays in the periodic crystal. Experimentally, we fabricated an eight-node *LC* ring with time-varying capacitances and observed wave localization near the prescribed instant at which we switched off the disorder. The same approach could be extended to media in which both the spatial couplings and the temporal modulation fluctuate. Such systems would allow us to investigate whether disorder can create a topological event confined near both a particular position and a particular instant. Moreover, the designed LC circuit allows us to explore more types of temporal topological phases beyond the two-layer PTC studied here. Our work extends the concept of topological Anderson insulators to the time domain, provides a programmable platform for exploring disorder-induced topological phases in time-varying systems and opens a new route to controlling when electric signals localize.

## Methods.

**Circuit board fabrication.** We design the eight-node ring circuit in Fig. 3(a) using LCEDA. The six-layer printed circuit board (PCB) is $2\,\mathrm{mm}$ thick and uses a TG170 substrate with 2 oz copper foil on all inner and outer layers. We route signals on the top and bottom layers and inner layer 4. Inner layers 1 and 3 serve as power planes and inner layer 2 as the ground plane. Each ground pad connects to the ground plane through a nearby via. The eight circuit units are arranged in sequence along the long edge of the board. We connect successive nodes from 1 to 8 with $0.8\,\mathrm{mH}$ inductors and close the ring with an identical inductor between nodes 8 and 1. Each unit has a separate excitation input and a port for measuring the node voltage. The excitation signal reaches each node through a coupling capacitor ($C_{\mathrm{d}} = 150\,\mathrm{pF}$) and a switch. At each node, the time-varying capacitor module consists of an AD633 analog multiplier and a bank of surface-mount capacitors ($C_0 = 1.5\,\mathrm{\mu F}$). The X1 input of the multiplier connects to the local node and the Y1 input to the common modulation line. The X2 and Y2 inputs and the summing input Z are grounded. We connect $0.1\,\mathrm{\mu F}$ decoupling capacitors to the supply pins of the multiplier to suppress power supply noise.

**Experimental measurements.** We power the eight multipliers with a $\pm 18\,\mathrm{V}$ DC supply and set the excitation frequency to $f_{\mathrm{d}} = 7.54\,\mathrm{kHz}$. $V_d$ denotes the peak source voltage. The sources at nodes 1 and 5 have a peak amplitude of $10\,\mathrm{V}$, and those at nodes 2, 4, 6 and 8 have a peak amplitude of $7.07\,\mathrm{V}$. The initial phase is $45°$ at nodes 1, 2 and 8 and $225°$ at nodes 4, 5 and 6. We set the excitation voltage to zero at nodes 3 and 7. All eight switches share the gate signal $S(t)$. After five drive cycles, the falling edge disconnects the sources and starts the first layer of the modulation sequence. We use $\varepsilon_{\mathrm{ref}} = 4.6$. The two reference layers have control voltages of $7.83\,\mathrm{V}$ and $7.37\,\mathrm{V}$ and durations of $165.7\,\mu\mathrm{s}$ and $182.3\,\mu\mathrm{s}$, respectively. In each of the first 20 pairs, the first layer has a fixed duration. For Fig. 3(g), we vary $W$ from 0.5 to 1.5 in steps of 0.1. We measure the voltage response for 30 distinct disorder sequences at each disorder strength. We use the switching times of each sequence to divide the measured trace into 20 disordered and 20 periodic layer pairs. We locate the global maximum of $|V_1(t)|$ over all 40 pairs and record the index $j_{\mathrm{peak}}$ of the pair containing it. We place the origin at the boundary between pairs 20 and 21 and assign each peak to the center of its pair, $m_{\mathrm{peak}} = j_{\mathrm{peak}} - 20.5$. Negative and positive values of $m_{\mathrm{peak}}$ denote peaks before and after the interface, respectively. One unit on this axis corresponds to one layer pair, whose duration can vary in the disordered segment. For each $W$, we estimate the probability for each pair by dividing the number of traces that peak in that pair by thirty.